\pdfoutput=1
\documentclass[aps,prb,reprint,superscriptaddress,floatfix]{revtex4-1}
\usepackage[utf8]{inputenc}
\usepackage{amsmath,amssymb}
\usepackage{graphicx}
\usepackage{dcolumn}
\usepackage{bm}
\usepackage{hyperref}
\usepackage{color}
\usepackage{booktabs}
\usepackage{float}

\definecolor{BLUE}{rgb}{0,0,1}
\definecolor{RED}{rgb}{1,0,0}
\definecolor{GREEN}{rgb}{0,0.5,0}
\hypersetup{colorlinks=true, linkcolor=blue, citecolor=blue, urlcolor=blue}
\AtBeginDocument{\hypersetup{colorlinks=true, linkcolor=blue, citecolor=blue, urlcolor=blue}}

\begin{document}
\raggedbottom

\title{Local Cubic Field Theory for Antiferromagnetic Domain Walls under Spin-Orbit Field}

\author{J. A. V\'{e}lez}
\email{javier@christinetech.ai}
\affiliation{Christine Technologies Inc., Sacramento, CA 95811, USA}
\affiliation{Donostia International Physics Center, 20018 San Sebastián, Spain.}

\author{Marta Yanguas}
\affiliation {Instituto de Ciencia de Materiales de Madrid, CSIC, Cantoblanco, 28049 Madrid, Spain}

\author{Mu-Kun Lee}
\affiliation {Department of Applied Physics, Waseda University, Okubo, Shinjuku-ku, Tokyo 169-8555, Japan}

\author{Theodor Griepe}
\affiliation {Instituto de Ciencia de Materiales de Madrid, CSIC, Cantoblanco, 28049 Madrid, Spain}

\author{D. Laroze}
\affiliation{Instituto de Alta Investigaci{\'o}n, Universidad de Tarapac{\'a}, Casilla 7D, Arica, Chile}

\author{Masahito Mochizuki}
\affiliation{Department of Applied Physics, Waseda University, Okubo, Shinjuku-ku, Tokyo 169-8555, Japan}

\author{U. Atxitia}
\affiliation{Instituto de Ciencia de Materiales de Madrid, CSIC, Cantoblanco, 28049 Madrid, Spain\looseness=-1}

\author{R. M. Otxoa}
\email{ro274@cam.ac.uk}
\affiliation{Hitachi Cambridge Laboratory, J. J. Thomson Avenue, Cambridge CB3 0HE, United Kingdom\looseness=-1}

\begin{abstract}
We present a local cubic field theory that describes the static properties of 1D topological solitons, using $90^\circ$ domain walls in biaxial antiferromagnets as an example case. By transforming the forced sine-Gordon equation, we show that the spatial profile exactly satisfies, at every point of the wall, a Cardano-type cubic equation whose local control parameter encodes the exchange landscape. This yields exact analytical expressions for the soliton boundaries, a universal central saturation field, and a parameter-free closed form for the DW width, which we intrinsically connect to the underlying spin-wave (SW) spectrum. Atomistic simulations of $\text{Mn}_2\text{Au}$ driven by spin-orbit fields confirm our analytical predictions with excellent quantitative agreement across the entire stability range, up to the critical saddle-node bifurcation point.
\end{abstract}

\maketitle

\section{Introduction}
Domain walls (DWs) in antiferromagnetic (AFM) materials have emerged as promising objects in modern spintronics for robust, high-speed memory and logic applications~\cite{Jungwirth2016, Jungwirth2018, BaltzRevModPhys2018, Gomonay2014LTP, Gomonay2018NP, Smejkal2018NP}. Unlike their ferromagnetic counterparts, AFM DWs lack a net magnetic moment, rendering them invisible to stray fields, enabling high-density integration without cross-talk, and providing intrinsic robustness against external magnetic perturbations~\cite{Manchon2019, Olejnik2017NC}. Furthermore, the terahertz-scale dynamics and stability of these topological solitons make them viable candidates as tunable artificial synapses for energy-efficient neuromorphic computing architectures~\cite{Godinho2024, Velez2025Reservoir, Zhou2025Reservoir, Ababei2021}. In addition, the high-speed displacement of AFM DWs forms the physical basis for dense data storage concepts, such as antiferromagnetic racetrack memories, and advanced memory-in-logic operations~\cite{Parkin2015, Tomasello2017, Luo2020, Lan2017}.

Various physical mechanisms have been developed to excite and manipulate AFM DWs. Early theoretical efforts explored conventional spin-transfer torques (STT) and spin-orbit torques (SOT) to drive AFM textures~\cite{haldane1983nonlinear, hals2011phenomenology, Tveten2013PRL, tveten2014antiferromagnetic, kim2014propulsion}. This was followed by the theoretical prediction~\cite{zelezny2014relativistic} and experimental verification~\cite{wadley2016electrical, Bodnar2018Mn2Au} of N\'{e}el-type SOT generated by staggered relativistic fields, which can drive DWs at velocities up to several kilometers per second~\cite{gomonay2016high, Shiino2016,otxoa2021topologically}. Recent analytical and numerical advancements have revealed further features of current-driven dynamics, predicting multiple Walker breakdowns~\cite{lee2024predicted} and exact dynamical regimes beyond standard Lorentz contraction limits in the presence of Dzyaloshinskii-Moriya interactions~\cite{lee2026exact}. In parallel, ultrafast laser optical torques have emerged as an alternative mechanism to excite coherent AFM spin dynamics on picosecond timescales~\cite{kimel2004laser, gavriloaea2025efficient, Ross2024}.

The antiferromagnetic material $\text{Mn}_2\text{Au}$ occupies a central position in this field~\cite{Barthem2013, Meinert2018}. Materials such as $\text{CuMnAs}$ and $\text{Mn}_2\text{Au}$ possess layered crystal structures that enable efficient generation of staggered spin-orbit fields~\cite{wadley2016electrical, Bodnar2018Mn2Au}. Crucially, these systems exhibit stable multi-domain configurations containing both $180^\circ$ and $90^\circ$ DWs, whose current-driven precessional motion and switching have been imaged and modeled~\cite{reimers2020direct, Bodnar2018Mn2Au, Jenkins2024Mn2AuPermalloy, theodorou2026profile}. In $\text{CuMnAs}$, experimental imaging has revealed both $180^\circ$ and $90^\circ$ DWs~\cite{krizek2022defect}, with the latter reaching atomically sharp profiles~\cite{krizek2022atomically}. In $\text{Mn}_2\text{Au}$, DWs exhibit relativistic dynamics with Lorentz contraction~\cite{Shiino2016,gomonay2016high,Otxoa2020, otxoa2020giant,lee2026exact, Caretta2020}, elastic and inelastic collisions~\cite{otxoa2023tailoring}, and magnon emission~\cite{tatara2020magnon}. Recently, analytical solutions have demonstrated that transverse spin-orbit fields can drive DW dynamics beyond the standard Lorentz contraction limit when Dzyaloshinskii-Moriya interactions are taken into account~\cite{lee2026exact}. Furthermore, the $90^\circ$ DWs in $\text{Mn}_2\text{Au}$, characteristic of biaxial symmetry, can be manipulated via laser-induced optical torques~\cite{gavriloaea2025efficient}, interact with spin waves (SWs) as polarization retarders~\cite{ye2021magnetically, lan2017antiferromagnetic}, and have been proposed as key functional elements for neuromorphic computing~\cite{Velez2025Reservoir, Godinho2024, Zhou2025Reservoir} and ultrafast optical switching~\cite{gavriloaea2025efficient, Ross2024}.

From a theoretical standpoint, the dynamics of DWs in AFMs is described by the sine-Gordon equation (SGE)~\cite{kosevich1990magnetic, barone1982physics, rama2020steady, RamaEiroa2022}. However, the effect of a transverse SOT field on the static DW profile remains unexplored. Until now, theoretical characterizations have largely treated the boundaries, center, and width of the DW as separate problems.

From a broader mathematical-physics perspective, this system serves as a realization of a $(1+1)$-dimensional classical sine-Gordon field subjected to an external driving potential. The sine-Gordon model is known for its integrability and topological soliton solutions~\cite{Rajaraman1982, Manton2004, Braun2004}. However, the presence of a transverse driving term breaks this integrability. Deformations of such solitons have traditionally been analyzed using the collective-coordinate approximation~\cite{Thiele1973, Tretiakov2008}, which reduces the continuum field to a rigid particle degree of freedom. While computationally convenient, this rigid ansatz fails to capture local coordinate-dependent deformations of the magnetic profile under non-integrable transverse driving~\cite{Kivshar1989}. A local field-theoretic formulation is therefore required.

In this work, we demonstrate that the static SGE with a transverse field admits a formulation in which every spin of the DW satisfies the Cardano cubic equation, with a spatially varying control parameter $\beta_{\mathrm{eff}}(x)$ that encodes the exchange curvature as a local effective magnetic field. We show how the boundaries, topological charge, and width emerge systematically from this equation. The exact DW width is obtained in terms of an exchange integral $I(y)$ that contains all information about the static profile. Furthermore, we derive an intrinsic relation between the DW width and the elementary SW excitations~\cite{lendinez2026universal}, connecting the static solitonic profile to the dynamic magnetic spectrum.

The remainder of this paper is organized as follows. Section~II summarizes the reduction of the atomistic model of $\text{Mn}_2\text{Au}$ to the static SGE, whose full microscopic derivation is given in Appendix~\ref{app:microscopic_derivation}. Section~III introduces the control fields and parameters of the problem. Section~IV derives the local cubic equation, the central result of this work, and Section~V analyzes its particular cases: the boundaries, the center, and the intermediate regions of the DW. Section~VI establishes the exact factorization of the quadrature function, which Section~VII employs to obtain the exact DW width in terms of the exchange integral $I(y)$. Section~VIII validates all predictions against atomistic simulations and Section~IX connects the DW width to the SW spectrum; finally, we present our conclusions. Appendix~\ref{app:microscopic_derivation} provides the microscopic derivation and Appendix~\ref{app:cardano} reviews the standard solution of the Cardano cubic.

\section{From the Atomistic Model to the Sine-Gordon Equation}
The derivation of the SGE from the microscopic atomistic model of $\text{Mn}_2\text{Au}$ is detailed in Appendix~\ref{app:microscopic_derivation}. By formulating the microscopic Hamiltonian with exchange interactions and in-plane tetragonal anisotropy, the system dynamics are reduced to a single partial differential equation for the azimuthal angle $\phi(x,t)$ of the N\'eel vector. 

In the static regime, the inertial and dissipative terms vanish, yielding the static SGE:
\begin{equation}
    \frac{\partial^2\phi}{\partial x^2} + \frac{\sin(4\phi)}{4\Delta_0^2} + h_y \cos\phi = 0, \label{eq:static_SGE}
\end{equation}
where $\phi(x)$ is the in-plane azimuthal angle of the N\'eel vector $\mathbf{l}=(\cos\phi,\sin\phi,0)$, $\Delta_0=\sqrt{a_{\mathrm{ex}}/(8K_{4\parallel})}$ is the zero-field DW width, and $h_y = 4\mu_s H_{\mathrm{SO}}^y/a_{\mathrm{ex}}$ is the reduced transverse spin-orbit field. Here $a_{\mathrm{ex}} = 8 a_0^2 ( J_3 + |J_1|/2 )$ is the effective exchange stiffness, with $a_0$ the lattice constant, $J_1<0$ the interlayer antiferromagnetic and $J_3>0$ the intralayer ferromagnetic exchange constants of $\text{Mn}_2\text{Au}$, $K_{4\parallel}$ the in-plane tetragonal anisotropy, and $\mu_s$ the atomic magnetic moment (Appendix~\ref{app:microscopic_derivation}).

\section{\texorpdfstring{Control Fields and Parameters}{Control Fields and Parameters}}

\begin{figure}[tb]
\centering
\includegraphics[width=\columnwidth]{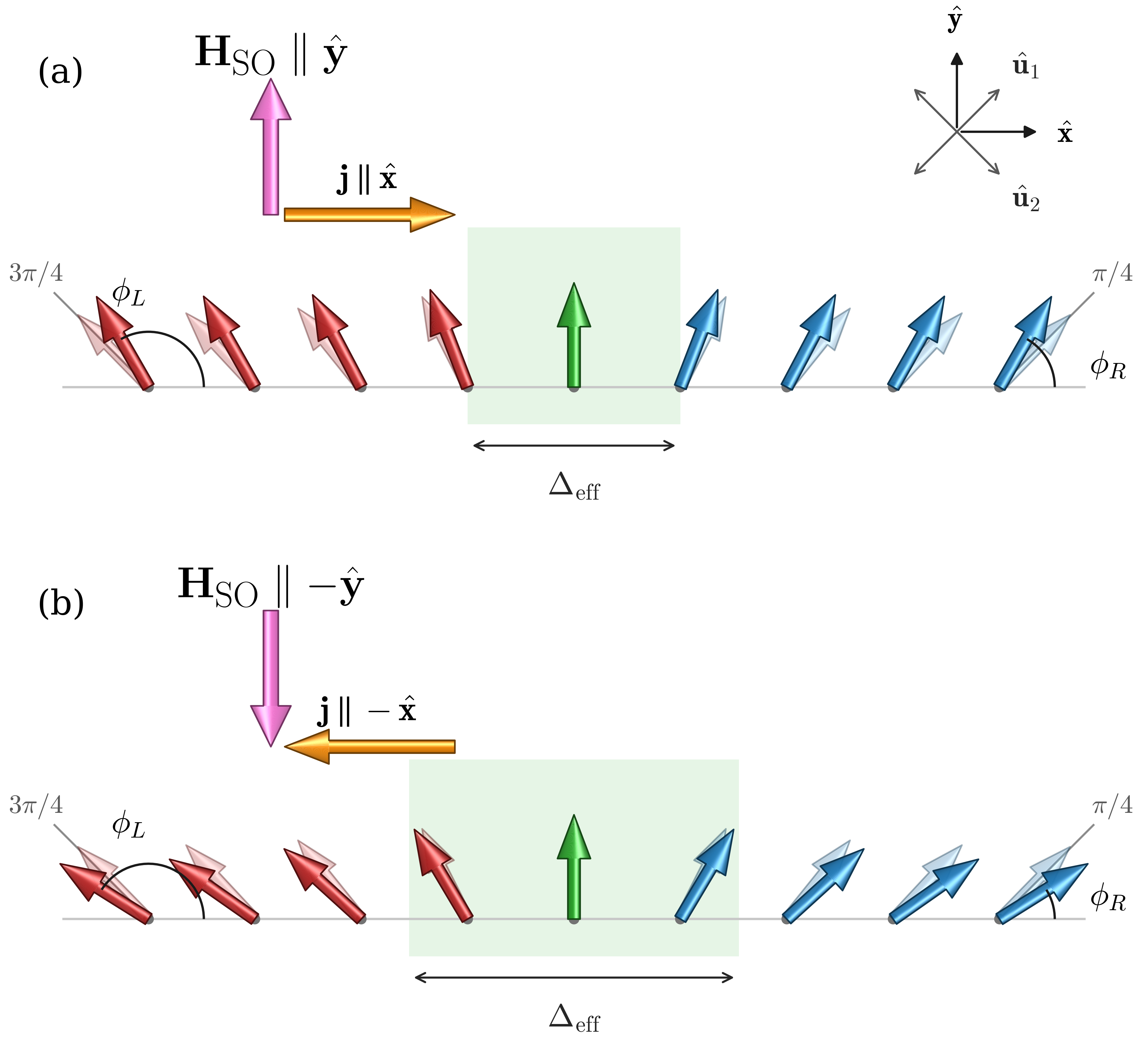}
\caption{Schematic of the $90^\circ$ DW in $\text{Mn}_2\text{Au}$ under the staggered spin-orbit field $\mathbf{H}_{\mathrm{SO}}$ generated by the current $\mathbf{j}$. Solid arrows represent the N\'{e}el vector, which rotates from $\phi_R$ ($x \to +\infty$) to $\phi_L$ ($x \to -\infty$) across the wall region of width $\Delta_{\mathrm{eff}}$ (green band); semitransparent arrows show the initial zero-field configuration, whose boundaries $\phi_R = \pi/4$ and $\phi_L = 3\pi/4$ are aligned with the easy axes $\hat{\mathbf{u}}_{1,2} = (\hat{\mathbf{x}} \pm \hat{\mathbf{y}})/\sqrt{2}$ (thin gray rays). The central spin (green) is pinned at $\phi = \pi/2$ and remains unaffected by the field. (a) For $\mathbf{H}_{\mathrm{SO}} \parallel +\hat{\mathbf{y}}$ ($u>0$, $\mathbf{j} \parallel \hat{\mathbf{x}}$), the boundary spins rotate towards the field, $\phi_R \to \pi/2 \leftarrow \phi_L$: the DW closes and its topological charge decreases ($Q < Q_0$), approaching the uniform monodomain state at $u = u_{\mathrm{sat}}$. (b) For $\mathbf{H}_{\mathrm{SO}} \parallel -\hat{\mathbf{y}}$ ($u<0$, $\mathbf{j} \parallel -\hat{\mathbf{x}}$), the boundary spins rotate away from $\hat{\mathbf{y}}$: the DW opens and $Q$ grows ($Q > Q_0$) up to the saddle-node bifurcation that terminates the static branch at $u = -1$.}
\label{fig:schematic}
\end{figure}

We consider a $90^\circ$ DW in a biaxial AFM ($\text{Mn}_2\text{Au}$)~\cite{Bodnar2018Mn2Au, Bodnar2019, reimers2020direct, Grigorev2022} under a transverse spin-orbit field $h_y$. As illustrated in Fig.~\ref{fig:schematic}, in the static regime the azimuthal angle $\phi(x)$ of the N\'{e}el vector satisfies the static SGE, Eq.~\eqref{eq:static_SGE}. The critical field at which the static DW solution ceases to exist, corresponding to a saddle-node bifurcation~\cite{Strogatz2015, Kuznetsov1998} (Appendix~\ref{app:cardano}), is
\begin{equation}
    h_c = \frac{1}{\Delta_0^2} \sqrt{\frac{2}{27}}, \quad u \equiv \frac{h_y}{h_c} \in [-1, u_{\mathrm{sat}}],
\end{equation}
where $u$ is the dimensionless reduced field and $u_{\mathrm{sat}} = \sqrt{27/2} \approx 3.674$ is the reduced field value at the DW center. In physical units, the bifurcation field is
\begin{equation}
    H_c = \sqrt{\frac{8}{27}} \frac{K_{4\parallel}}{\mu_s} \approx 0.544 \frac{2K_{4\parallel}}{\mu_s},
\end{equation}
which depends solely on the in-plane tetragonal anisotropy $K_{4\parallel}$ and the atomic magnetic moment $\mu_s$, and is independent of the exchange stiffness $a_{\mathrm{ex}}$. Similarly, the central saturation field corresponds to
\begin{equation}
    H_{\mathrm{sat}} = u_{\mathrm{sat}} H_c = \sqrt{\frac{27}{2}} \sqrt{\frac{8}{27}} \frac{K_{4\parallel}}{\mu_s} = \frac{2K_{4\parallel}}{\mu_s} \equiv H_K,
\end{equation}
which matches the intrinsic in-plane tetragonal anisotropy field of the crystal. We define the dimensionless control parameter
\begin{equation}
    \beta \equiv -\Delta_0^2 h_y = -\sqrt{\frac{2}{27}} u.
\end{equation}

\section{Unified Solution: The Local Cubic Equation}
To establish a unified framework for the static profile, we use the trigonometric identity $\sin(4\phi) = 4\sin\phi\cos\phi(1 - 2\sin^2\phi)$. Substituting this expansion into the static SGE, Eq.~\eqref{eq:static_SGE}, yields
\begin{equation}
    \partial_{xx}\phi + \cos\phi \left[ \frac{\sin\phi(1 - 2\sin^2\phi)}{\Delta_0^2} + h_y \right] = 0.
\end{equation}
Using $h_y = -\beta / \Delta_0^2$ and defining the local projection $y_{\mathrm{loc}}(x) \equiv \sin\phi(x)$, the bracketed term can be written in polynomial form as
\begin{equation}
    \frac{\sin\phi(1 - 2\sin^2\phi)}{\Delta_0^2} + h_y = -\frac{1}{\Delta_0^2}(2y_{\mathrm{loc}}^3 - y_{\mathrm{loc}} + \beta).
\end{equation}
This factorization leads directly to the central result of this work: at each position $x$ across the DW, the local projection $y_{\mathrm{loc}}(x) = \sin\phi(x)$ satisfies the Cardano cubic equation
\begin{equation}
    2y_{\mathrm{loc}}^3(x) - y_{\mathrm{loc}}(x) + \beta_{\mathrm{eff}}(x) = 0, \label{eq:central_cubic}
\end{equation}
where the effective local control parameter is
\begin{equation}
    \beta_{\mathrm{eff}}(x) = \beta - \Delta_0^2 \frac{\partial_{xx}\phi(x)}{\cos\phi(x)}. \label{eq:beta_eff}
\end{equation}
The cubic $2y^3 - y + \beta = 0$ preserves its structural form at every point $x$, with the local exchange curvature absorbed entirely into $\beta_{\mathrm{eff}}(x)$. Defining the effective reduced field $u_{\mathrm{eff}}(x) \equiv -\beta_{\mathrm{eff}}(x) / \sqrt{2/27}$, where the scale factor $\sqrt{2/27}$ arises from the discriminant of the depressed cubic (Appendix~\ref{app:cardano}), each spin responds to the effective field
\begin{equation}
    u_{\mathrm{eff}}(x) = u + \frac{\Delta_0^2}{\sqrt{2/27}} \frac{\partial_{xx}\phi(x)}{\cos\phi(x)}.
\end{equation}
In the reference frame of each individual spin at position $x$, the magnetic moment experiences the applied field $h_y$ (the bare $\beta$ term) and the exchange torque from its neighbors, represented by the curvature $\partial_{xx}\phi$. This exchange torque is projected onto the transverse direction by dividing by $\cos\phi = l_x$, which corresponds to the component of the N\'{e}el vector perpendicular to the applied field $\mathbf{H}_{\mathrm{SO}} \parallel \hat{\mathbf{y}}$. Because the local moment responds to the sum of external and internal torques, it behaves as if subject to the total effective parameter $\beta_{\mathrm{eff}}(x)$. The DW is therefore a self-organized topological configuration where the exchange curvature self-consistently shifts each spin onto the exact Cardano cubic manifold.

\section{Particular Cases}
By examining the DW in different spatial regions, we can track how the effective internal field modulates the spin profile. 

Starting at the asymptotic boundaries of the DW ($x \to \pm\infty$), the profile becomes flat, so the spatial curvature $\partial_{xx}\phi$ vanishes. Consequently, the effective control parameter reduces to the bare external field, $\beta_{\mathrm{eff}} \to \beta$, and $u_{\mathrm{eff}} \to u$. In this limit, the position-dependent local cubic reduces to the algebraic Cardano cubic $2y^3 - y + \beta = 0$. The physical roots of this equation correspond to the equilibrium angles of the N\'{e}el vector in the domains, yielding $y_R = \sin\phi_R$ at $x \to +\infty$ and $y_L = \sin\phi_L$ at $x \to -\infty$. The topological charge is $Q = (\phi_L - \phi_R)/(2\pi) = (\pi - 2\arcsin y)/(2\pi)$, where $y \equiv y_R$ by convention. Solving the roots explicitly (Appendix~\ref{app:cardano}), for the subcritical regime ($|u| \le 1$) the physical root is given by $y(u) = \sqrt{2/3} \cos\left( \frac{1}{3}\arccos u \right)$. In the supercritical regime ($u > 1$), the root continues as $y(u) = \sqrt{2/3} \cosh\left( \frac{1}{3}\operatorname{arccosh} u \right)$.

At the center of the DW ($x = x_0$), the azimuthal angle reaches $\phi(x_0) = \pi/2$. Because $\cos\phi(x_0) = 0$, evaluating $\beta_{\mathrm{eff}}$ appears to present an indeterminacy. However, from the static SGE we have the identity $\partial_{xx}\phi / \cos\phi = -[\sin\phi(1 - 2\sin^2\phi) - \beta] / \Delta_0^2$. Evaluating this at $\sin\phi = 1$ yields $(1 + \beta)/\Delta_0^2$. Substituting this into Eq.~\eqref{eq:beta_eff} gives $\beta_{\mathrm{eff}}(x_0) = -1$, so the effective reduced field at the center is strictly $u_{\mathrm{eff}}(x_0) = u_{\mathrm{sat}} = \sqrt{27/2} \approx 3.674$. At the DW center, the local effective field reaches a saturation value that is independent of the applied external field $h_y$. As noted in Sec.~III, this saturation value corresponds to the intrinsic in-plane tetragonal anisotropy field of the crystal, $H_{\mathrm{sat}} = H_K = 2K_{4\parallel}/\mu_s$.

For intermediate positions ($x \neq x_0$ and finite $x$), the effective parameter $\beta_{\mathrm{eff}}(x)$ varies continuously between the external field boundary condition $\beta$ and the central saturation value $-1$. Equivalently, the reduced effective field $u_{\mathrm{eff}}(x)$ increases from $u$ at the boundaries to $u_{\mathrm{sat}}$ at the center. The profile of this effective field well is symmetric about the core, $u_{\mathrm{eff}}(x_0 + s) = u_{\mathrm{eff}}(x_0 - s)$, and its normalized shape $[u_{\mathrm{eff}}(x) - u] / (u_{\mathrm{sat}} - u)$ is invariant under changes in the applied field, decaying with a characteristic length scale $\Delta$ as $\operatorname{sech}^2((x - x_0)/\Delta)$. In essence, each spin across the DW responds to the gradient curvature, adjusting its angle to satisfy the local cubic equation everywhere.

\section{Exact Factorization and Quadrature Function}
Multiplying Equation~\eqref{eq:static_SGE} by $\partial_x\phi$ allows integration to obtain the quadrature relation $\frac{1}{2}(\partial_x\phi)^2 = F(\phi; h_y)$, where the quadrature function is
\begin{equation}
    F(\phi; h_y) = \frac{\cos(4\phi) - \cos(4\phi_R)}{16\Delta_0^2} - h_y [\sin\phi - \sin\phi_R],
\end{equation}
where the integration constant is fixed by the boundary condition $F(\phi_R) = 0$.

Transforming into spin space via the substitutions $w = \sin\phi$ and the boundary Cardano root $y = \sin\phi_R$, this quadrature function factorizes as
\begin{equation}
    F(\phi; h_y) \Delta_0^2 = \frac{1}{2} (w - y)^2 g(w, y), \label{eq:factorization}
\end{equation}
where $g(w, y) \equiv w^2 + 2yw + 3y^2 - 1$. This factorization follows from the identity $\cos(4\phi) - \cos(4\phi_R) = -8(w^2 - y^2)(1 - w^2 - y^2)$ together with the linear field contribution $\beta(w - y)$, where $y$ satisfies $2y^3 - y + \beta = 0$. The squared factor $(w - y)^2$ ensures a zero of second order at the domain boundaries ($w = y$), satisfying $F(\phi_R) = 0$ and $\left. \partial_w F \right|_{w=y} = 0$. This guarantees that the DW tails decay asymptotically into the domains without spatial oscillations. Meanwhile, the factor $g(w, y)$ reflects the curvature of the effective potential, vanishing at the saddle-node bifurcation limit where the wall ceases to exist.

\section{Exact Width via Exchange Integral}
To determine the effective width of the DW, we match the exact continuum exchange energy to the energy of the standard collective-coordinate profile.

The exchange energy density is defined as $\varepsilon_{\mathrm{ex}} = \frac{a}{2} (\partial_x\phi)^2$, where $a = a_{\mathrm{ex}} / (4a_0)$ represents the macroscopic exchange stiffness of the lattice. Using the quadrature relation $(\partial_x\phi)^2 = 2F$, the total exchange energy stored in the DW is
\begin{equation}
    E_{\mathrm{ex}} = \int_{-\infty}^{+\infty} \frac{a}{2} (\partial_x\phi)^2 dx = a \int_{-\infty}^{+\infty} F(\phi; h_y) dx.
\end{equation}
Transforming from the spatial coordinate $x$ to the angular variable $\phi$ via $dx = d\phi / \sqrt{2F}$, the exchange energy becomes
\begin{equation}
    E_{\mathrm{ex}} = \frac{a}{\sqrt{2}} \int_{\phi_R}^{\phi_L} \sqrt{F(\phi; h_y)} d\phi.
\end{equation}
Substituting the factored quadrature from Eq.~\eqref{eq:factorization} into the integrand yields
\begin{equation}
    \sqrt{F} = \frac{1}{\sqrt{2} \Delta_0} (w - y)\sqrt{g(w, y)}.
\end{equation}
Transforming the integration variable to $w = \sin\phi$, with $d\phi = dw / \sqrt{1 - w^2}$, and using the reflection symmetry $\phi_L = \pi - \phi_R$, the exchange energy simplifies to
\begin{equation}
    E_{\mathrm{ex}} = \frac{a}{\Delta_0} I(y),
\end{equation}
where the exchange integral $I(y)$ is defined as
\begin{equation}
    I(y) = \int_{y}^{1} \frac{(w - y)\sqrt{w^2 + 2yw + 3y^2 - 1}}{\sqrt{1 - w^2}} dw. \label{eq:exchange_integral}
\end{equation}
This integral incorporates the structural deformation of the wall profile induced by the transverse field.

To obtain the effective DW width $\Delta_{\mathrm{eff}}$, we match this energy to that of the collective-coordinate trial profile $\phi(x) = \phi_R + 4Q \arctan\left[ e^{(x_0 - x)/\Delta} \right]$, which is the exact solution of Eq.~\eqref{eq:static_SGE} at zero field ($h_y = 0$) and serves as a single-scale ansatz for $h_y \neq 0$. The spatial derivative of this profile is
\begin{equation}
    \partial_x\phi = -\frac{2Q}{\Delta} \operatorname{sech}\left( \frac{x - x_0}{\Delta} \right).
\end{equation}
Integrating the squared gradient over space yields the exchange energy of the ansatz:
\begin{equation}
    E_{\mathrm{ex}}^{\mathrm{ansatz}} = \frac{a}{2} \int_{-\infty}^{+\infty} \frac{4Q^2}{\Delta^2} \operatorname{sech}^2\left( \frac{x - x_0}{\Delta} \right) dx = \frac{4aQ^2}{\Delta},
\end{equation}
where we have used $\int_{-\infty}^{+\infty} \operatorname{sech}^2(t) dt = 2$. Equating $E_{\mathrm{ex}} = E_{\mathrm{ex}}^{\mathrm{ansatz}}$ determines the effective width:
\begin{equation}
    \frac{\Delta_{\mathrm{eff}}(h_y)}{\Delta_0} = \frac{4Q^2(y)}{I(y)}. \label{eq:width_formula}
\end{equation}
In the zero-field limit ($h_y = 0$), the boundary condition is $y_0 = 1/\sqrt{2}$ (corresponding to a symmetric $90^\circ$ DW), which gives $Q_0 = 1/4$ and $4Q_0^2 = 1/4$. The integral $I(1/\sqrt{2})$ evaluates analytically via the substitution $w = \sin\theta$ to
\begin{equation}
    I(1/\sqrt{2}) = \int_{\pi/4}^{\pi/2} \left( \sin^2\theta - \frac{1}{2} \right) d\theta = \frac{1}{4}.
\end{equation}
Substituting this into Eq.~\eqref{eq:width_formula} recovers $\Delta_{\mathrm{eff}}/\Delta_0 = 1$, confirming that the width formula reproduces the equilibrium zero-field width $\Delta_0$ without adjustable parameters.

Alternatively, evaluating the exact quadrature in Eq.~\eqref{eq:factorization} at the DW core ($w = 1$) gives the exact central gradient $|\partial_x\phi|_{x=x_0} = \Delta_0^{-1}(1 - y)\sqrt{y(3y + 2)}$. Matching this gradient to the central slope $|\partial_x\phi|_{x=x_0} = 2Q/\Delta$ of the same trial profile yields the closed-form core-slope width
\begin{equation}
    \frac{\Delta(Q)}{\Delta_0} = \frac{2Q}{(1 - \cos\pi Q)\sqrt{\cos\pi Q\,(3\cos\pi Q + 2)}}, \label{eq:width_core}
\end{equation}
where $\cos\pi Q = \sin\phi_R = y$ connects the winding fraction $Q$ to the Cardano boundary root $y$, and $\Delta(Q)$ is the effective core width. Equation~\eqref{eq:width_core} requires no numerical integration and likewise satisfies $\Delta(Q_0)/\Delta_0 = 1$ at $Q_0 = 1/4$.

\section{Comparison with Atomistic Simulations}

\begin{figure}[tb]
\centering
\includegraphics[width=\columnwidth]{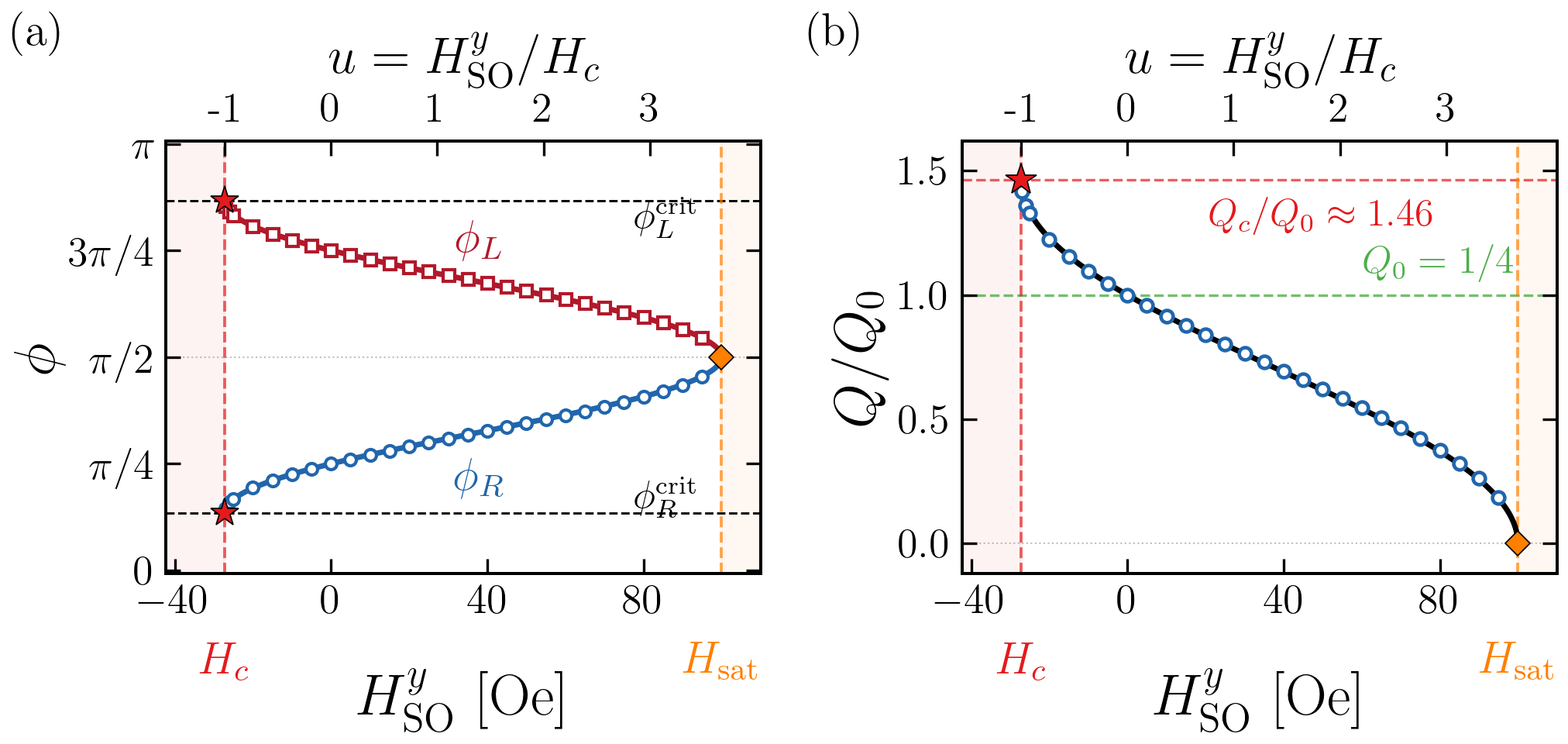}
\caption{Validation of the Cardano theory against atomistic simulations across the full stability range. (a) Left and right boundary angles $\phi_L$ and $\phi_R$ as a function of the transverse spin-orbit field $H_{\mathrm{SO}}^{y}$ and the reduced field $u$: the exact Cardano roots (lines) are compared against atomistic simulations (symbols), showing the saddle-node bifurcation at $H_c$ ($\phi_{R,L}^{\mathrm{crit}}$, stars) and the boundary-merging saturation at $H_{\mathrm{sat}}$ (diamond). (b) Evolution of the normalized topological charge $Q/Q_0$: the theory captures the continuous erosion from the zero-field state ($Q_0 = 1/4$) down to the monodomain state ($Q=0$) at $H_{\mathrm{sat}}$, as well as the charge swelling $Q_c/Q_0 \approx 1.46$ near the bifurcation field $H_c$.}
\label{fig:boundaries}
\end{figure}

To validate the theoretical framework, atomistic spin dynamics simulations of $\text{Mn}_2\text{Au}$ were performed using spin-model parameters established in previous ab initio and atomistic studies~\cite{Shick2010, Barthem2013, Roy2016, Evans2014, Collings_2023, ross2026temperature}. The dynamics of the normalized magnetic moments on each sublattice were integrated using the Landau-Lifshitz-Gilbert (LLG) equation coupled to a 5th-order Runge-Kutta scheme~\cite{rama2020steady}. The system was discretized with $6 \times 10^4$ computational cells along the $x$-axis. To preserve the stability of the $90^\circ$ DW, the transverse spin-orbit field $H_{\mathrm{SO}}^y$ was applied through an adiabatic ramp.

Following relaxation, static DW profiles were recorded for field plateaus in the range $H_{\mathrm{SO}}^y \in [-27, +95]$~Oe, covering the stability window $u \in [-0.99, 3.5]$ with $u \equiv h_y/h_c$. For each simulation, $\phi_R$ and $Q$ were determined from the averages of the spins at both ends of the chain. Keeping these values fixed, the profile $\phi(x)$ was fitted to
\begin{equation}
    \phi_{\mathrm{fit}}(x) = \phi_R + 4Q \arctan\left[ \exp\left( \frac{x_0 - x}{\Delta} \right) \right], \label{eq:phi_fit}
\end{equation}
by nonlinear least squares, with only $x_0$ and $\Delta$ as free parameters. We note that for $h_y \neq 0$, the assumed profile $\phi_{\mathrm{fit}}(x)$ in Eq.~\eqref{eq:phi_fit} is not the exact analytical solution of the forced SGE, Eq.~\eqref{eq:static_SGE}, because the transverse field deforms the soliton tails. Nonetheless, it provides an accurate trial representation around the wall core.

We first examine the DW boundaries. The boundary angles are obtained directly from the Cardano root $y(u) = \sin\phi_R$. Using the physical root $y(u) = \sqrt{2/3} \cos\left( \frac{1}{3}\arccos u \right)$ for $|u| \le 1$ and $y(u) = \sqrt{2/3} \cosh\left( \frac{1}{3}\operatorname{arccosh} u \right)$ for $u > 1$, the boundary angles are
\begin{equation}
    \phi_R(u) = \arcsin[y(u)], \quad \phi_L(u) = \pi - \phi_R(u). \label{eq:boundaries_fit}
\end{equation}
At zero field ($u = 0$), we obtain $y = 1/\sqrt{2}$, $\phi_R = \pi/4$, and $\phi_L = 3\pi/4$, describing a symmetric $90^\circ$ DW. At the negative critical field ($u = -1$, $H_{\mathrm{SO}}^y = -H_c \approx -27.2$~Oe), the stable and unstable roots coalesce in a saddle-node bifurcation at $y(-1) = 1/\sqrt{6}$ (Appendix~\ref{app:cardano}), yielding distinct boundary angles $\phi_R(-1) = \arcsin(1/\sqrt{6}) \approx 24.1^\circ$ and $\phi_L(-1) = \pi - \phi_R(-1) \approx 155.9^\circ$. This bifurcation terminates the original static $90^\circ$ DW branch while the two domain orientations remain separated. For $u < -1$, the dynamics can reorient the boundary domains toward the lower-half-plane minima and reorganize the wall into a texture with larger winding, outside the static description considered here. Conversely, at the positive saturation field ($u = u_{\mathrm{sat}} = \sqrt{27/2}$, $H_{\mathrm{SO}}^y = H_{\mathrm{sat}} \approx 99.8$~Oe), we have $y(u_{\mathrm{sat}}) = 1$, so both boundaries merge continuously at $\phi_R = \phi_L = \pi/2$ and the DW disappears into a uniform monodomain. The theoretical roots in Eq.~\eqref{eq:boundaries_fit} agree quantitatively with the simulations across all applied fields [Fig.~\ref{fig:boundaries}(a)].

Next, we examine the effective topological charge, expressed as
\begin{equation}
    Q(u) = \frac{1}{2} - \frac{\arcsin[y(u)]}{\pi}. \label{eq:charge_fit}
\end{equation}
Strictly speaking, because $\mathbf{l}$ and $-\mathbf{l}$ represent the same state in an antiferromagnet, a DW is a path in the real projective line $\mathbb{RP}^1$. While a $180^\circ$ wall forms a closed loop in $\mathbb{RP}^1$ carrying a discrete topological invariant ($Q = \pm 1/2$), a $90^\circ$ wall is an open path whose endpoints are anchored by the local minima of the tetragonal anisotropy potential. Under an applied transverse field, these minima shift continuously, causing the angular span $Q(u)$ to vary with the drive. At zero field ($u = 0$), $Q_0 = 1/4$. Approaching the bifurcation threshold ($u \to -1$), the wall broadens angularly to $Q_c / Q_0 \approx 1.46$ at the endpoint of the original static branch. Conversely, for large positive fields approaching saturation ($u \to u_{\mathrm{sat}} = \sqrt{27/2}$), $Q \to 0$ as the system approaches a uniform monodomain. The simulation data follow Eq.~\eqref{eq:charge_fit} without deviation [Fig.~\ref{fig:boundaries}(b)].

\begin{figure}[b]
\centering
\includegraphics[width=\columnwidth]{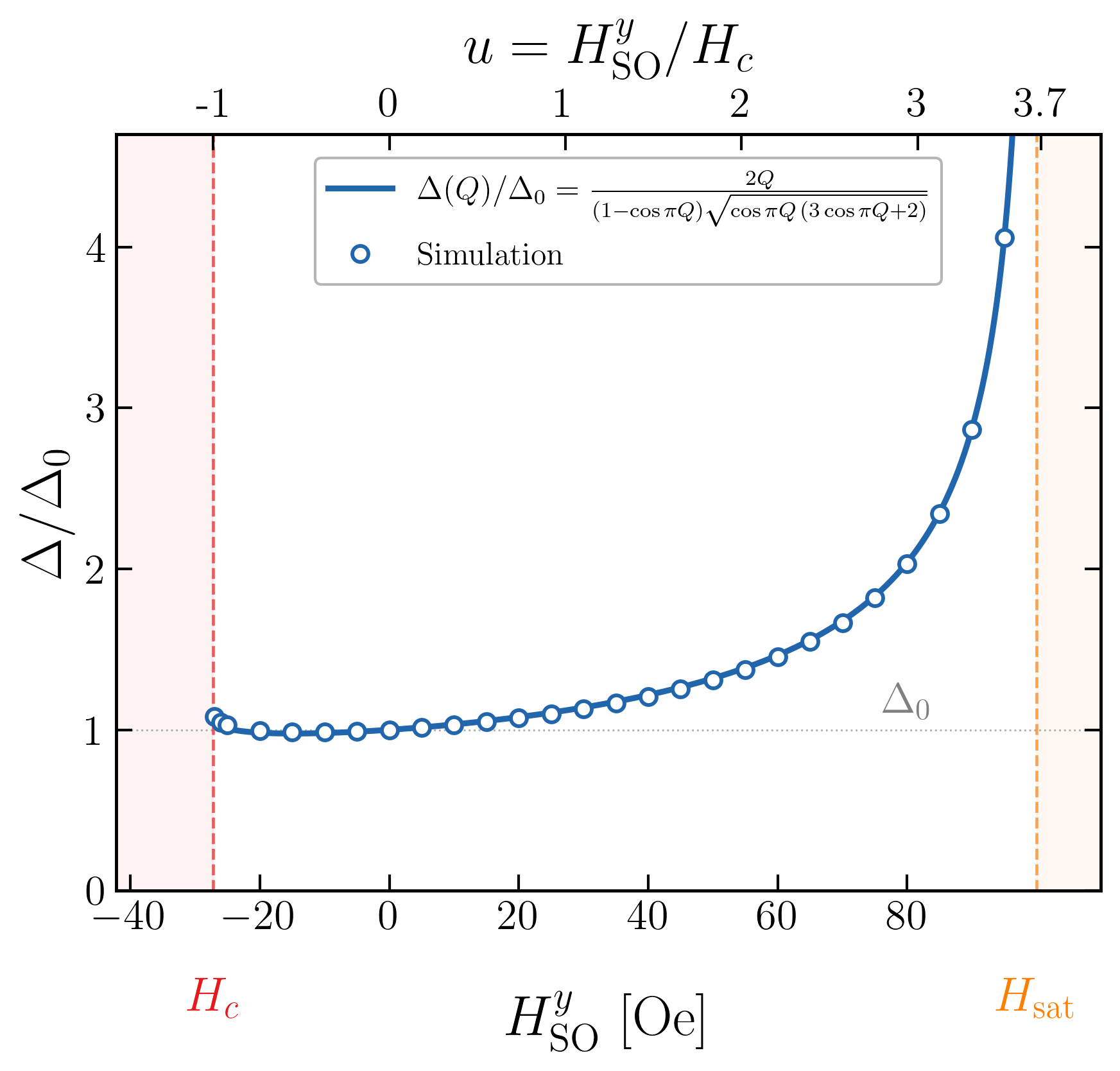}
\caption{Normalized DW width $\Delta/\Delta_0$ as a function of the transverse field. The parameter-free analytical prediction of Eq.~\eqref{eq:width_core} is compared against atomistic simulations up to the bifurcation threshold.}
\label{fig:width}
\end{figure}

Finally, we analyze the DW width across the stability window. Both the integral definition $\Delta_{\mathrm{eff}}(u)/\Delta_0$ in Eq.~\eqref{eq:width_formula} and the closed-form core-slope expression $\Delta(Q)/\Delta_0$ in Eq.~\eqref{eq:width_core} contain no adjustable parameters. For moderate fields ($|H_{\mathrm{SO}}^y| \le 25$~Oe), the analytical prediction in Eq.~\eqref{eq:width_core} deviates by less than $0.5\%$ from atomistic simulations. Near bifurcation ($H_{\mathrm{SO}}^y = -27$~Oe, $u \approx -0.99$), where the original static branch approaches its stability limit, the relative deviation remains below $1.7\%$ [Fig.~\ref{fig:width}].

\section{DW Width from the SW Spectrum}
\label{sec:sw_dw_width_mn2au}
A SW corresponds to a small-amplitude propagating twist of the order parameter, whereas a DW is a finite-amplitude static twist~\cite{lendinez2026universal}. In the long-wavelength limit, the curvature of the SW dispersion measures the stiffness against spatial gradients, while the gap measures the restoring force associated with magnetic anisotropy. Recently, Lend\'{\i}nez \emph{et al.}~\cite{lendinez2026universal} established an intrinsic connection between the DW width and the parameters of the elementary magnetic excitations in multisublattice magnets with uniaxial anisotropy. Whether such a connection applies to $\text{Mn}_2\text{Au}$, which possesses in-plane tetragonal rather than uniaxial anisotropy, is addressed here.

In particular, for a given SW branch $\alpha$ whose long-wavelength dispersion is
\begin{equation}
\omega_\alpha(\mathbf{k}) = \omega_0^\alpha + \mathcal{A}_\alpha (k a_0)^2 + \mathcal{O}(k^4),
\end{equation}
where $\mathcal{A}_\alpha$ is the quadratic SW stiffness, $\omega_0^\alpha$ is the corresponding energy gap, and $a_0$ is the lattice constant, the DW width is determined by the ratio $\mathcal{A}_\alpha / \omega_0^\alpha$. For multisublattice magnets, summing the contributions from all relevant branches yields~\cite{lendinez2026universal}
\begin{equation}
\label{eq:UniversalDW}
\delta_{\mathrm{DW}} = a_0 \sqrt{\sum_\alpha \frac{\mathcal{A}_\alpha}{\omega_0^\alpha}}.
\end{equation}
Furthermore, the channeling and transmission of SWs across AFM DWs~\cite{lan2017antiferromagnetic, park2021channeling, ye2021magnetically} underscore this direct physical correspondence between static localized textures and propagating magnons.

We derive the SW spectrum by expanding the atomistic Hamiltonian, Eq.~\eqref{eq:hamiltonian}, about the collinear N\'eel ground state, $\mathbf{S}_{iA}^{(0)} = +\hat{\mathbf{u}}_1$ and $\mathbf{S}_{iB}^{(0)} = -\hat{\mathbf{u}}_1$. To describe small fluctuations about this state, we use the orthogonal reference basis $\{\hat{\mathbf{u}}_1, \hat{\mathbf{u}}_2, \hat{\mathbf{z}}\}$, with $\hat{\mathbf{u}}_1 = (\hat{\mathbf{x}} + \hat{\mathbf{y}})/\sqrt{2} \parallel [110]$, $\hat{\mathbf{u}}_2 = (\hat{\mathbf{x}} - \hat{\mathbf{y}})/\sqrt{2} \parallel [1\bar{1}0]$, and $\hat{\mathbf{z}} \parallel [001]$. The transverse variables $\xi_{ir}$ and $\zeta_{ir}$ denote fluctuations along $\hat{\mathbf{u}}_2$ and $\hat{\mathbf{z}}$, respectively, so that $\delta\mathbf{S}_{ir} = \xi_{ir}\hat{\mathbf{u}}_2 + \zeta_{ir}\hat{\mathbf{z}}$ to linear order on sublattice $r \in \{A, B\}$. Retaining terms up to second order in amplitude, the harmonic Hamiltonian becomes, after Fourier transformation:
\begin{equation}
\mathcal{H}^{(2)} = \frac{1}{2}\sum_{\mathbf{k}}\left[ \boldsymbol{\xi}_{-\mathbf{k}}^{\mathrm{T}}\mathsf{K}_{\xi}(\mathbf{k})\boldsymbol{\xi}_{\mathbf{k}} + \boldsymbol{\zeta}_{-\mathbf{k}}^{\mathrm{T}}\mathsf{K}_{\zeta}(\mathbf{k})\boldsymbol{\zeta}_{\mathbf{k}} \right],
\end{equation}
where $\boldsymbol{\xi}_{\mathbf{k}}$ and $\boldsymbol{\zeta}_{\mathbf{k}}$ denote the Fourier transforms of the spin fluctuations. Although the magnetic unit cell contains four magnetic sublattices and supports four SW branches, mapping the system onto an effective two-sublattice model yields two distinct branches, each doubly degenerate.

In the two-sublattice basis,
\begin{equation}
\mathsf{K}_{\xi} = \begin{pmatrix} A_{\xi,\mathbf{k}} & -J_{AB,\mathbf{k}} \\ -J_{AB,\mathbf{k}}^{*} & A_{\xi,\mathbf{k}} \end{pmatrix}, \qquad \mathsf{K}_{\zeta} = \begin{pmatrix} A_{\zeta,\mathbf{k}} & J_{AB,\mathbf{k}} \\ J_{AB,\mathbf{k}}^{*} & A_{\zeta,\mathbf{k}} \end{pmatrix}. \label{matrix_fluctuations}
\end{equation}
Using the ordered-pair exchange sum of Eq.~\eqref{eq:hamiltonian}, the matrix elements in Eq.~\eqref{matrix_fluctuations} are
\begin{align}
A_{\xi,\mathbf{k}} &= -8J_1 - 2J_2 + 4J_3 C_k^{(3)} + 2K_{4\parallel}, \\
A_{\zeta,\mathbf{k}} &= -8J_1 - 2J_2 + 4J_3 C_k^{(3)} + 2K_{4\parallel} - 2K_{2\perp}, \\
J_{AB,\mathbf{k}} &= 8J_1 C_k^{(1)} + 2J_2 C_k^{(2)}.
\end{align}
The geometric factors $C_k^{(n)}$ describe the neighbor positions of shell $n$:
\begin{align}
C_k^{(1)} &= e^{ik_z d_1}\cos\!\left(\frac{k_x a_0}{2}\right)\cos\!\left(\frac{k_y a_0}{2}\right), \\
C_k^{(2)} &= e^{ik_z d_2}, \\
C_k^{(3)} &= 2 - \cos(k_x a_0) - \cos(k_y a_0),
\end{align}
where $d_1$ and $d_2$ are the vertical displacements associated with the $J_1$ and $J_2$ exchange paths, respectively.

The harmonic Hamiltonian generates the linearized Landau-Lifshitz equations:
\begin{equation}
\dot{\boldsymbol{\xi}}_{\mathbf{k}} = -\frac{\gamma}{\mu_s}\mathsf{K}_{\zeta}(\mathbf{k})\boldsymbol{\zeta}_{\mathbf{k}}, \qquad \dot{\boldsymbol{\zeta}}_{\mathbf{k}} = \frac{\gamma}{\mu_s}\mathsf{K}_{\xi}(\mathbf{k})\boldsymbol{\xi}_{\mathbf{k}}. \label{eq:linearized_LL}
\end{equation}
The squared SW frequencies correspond to the eigenvalues of $\mathsf{K}_{\zeta}(\mathbf{k})\mathsf{K}_{\xi}(\mathbf{k})$. Because both stiffness matrices share the sublattice eigenvectors with eigenvalues $\pm|J_{AB,\mathbf{k}}|$, the two positive-frequency branches are
\begin{equation}
\omega^\pm(\mathbf{k}) = \frac{\gamma}{\mu_s}\sqrt{\left(A_{\zeta,\mathbf{k}} \pm |J_{AB,\mathbf{k}}|\right)\left(A_{\xi,\mathbf{k}} \mp |J_{AB,\mathbf{k}}|\right)}. \label{eq:sw_full_mn2au}
\end{equation}
Here, the $-$ and $+$ signs denote the lower-energy in-plane and higher-energy out-of-plane modes, respectively. Because the N\'{e}el vector rotates within the easy plane across the DW, only the two degenerate in-plane branches couple to the DW profile.

For SWs propagating along the DW-normal direction, $\mathbf{k}=(k,0,0)$, the ratio between the SW stiffness and the energy gap of the in-plane modes, evaluated in the exchange limit ($|J_i| \gg K$), is
\begin{equation}
\frac{\mathcal{A}^-}{\omega_0^-} = \frac{J_3 + \frac{|J_1|}{2}}{2K_{4\parallel}}. \label{eq:sw_ratios_mn2au}
\end{equation}
Summing the two degenerate in-plane branches in Eq.~\eqref{eq:UniversalDW} yields
\begin{equation}
\delta_{\mathrm{SW}} = a_0 \sqrt{\sum_{\alpha=1}^2 \frac{\mathcal{A}^-}{\omega_0^-}} = a_0 \sqrt{\frac{J_3 + \frac{|J_1|}{2}}{K_{4\parallel}}}. \label{eq:dw_aprox}
\end{equation}

Comparing Eq.~\eqref{eq:dw_aprox} with the zero-field equilibrium width of the $90^\circ$ DW derived from the continuum sine-Gordon equation, with $a_{\mathrm{ex}} = 8 a_0^2(J_3 + |J_1|/2)$, gives
\begin{equation}
\Delta_0 = \sqrt{\frac{a_{\mathrm{ex}}}{8K_{4\parallel}}} = a_0 \sqrt{\frac{J_3 + \frac{|J_1|}{2}}{K_{4\parallel}}} = \delta_{\mathrm{SW}}, \label{eq:delta0_sw_identity}
\end{equation}
where $\Delta_0 = 50.8$~nm for the $\text{Mn}_2\text{Au}$ parameters in Table~\ref{tab:parameters}. Physically, linearizing the dynamic sine-Gordon equation around an easy axis ($\phi = \pi/4 + \delta\phi$) yields the relativistic dispersion $\omega^-(k) = \sqrt{(\omega_0^-)^2 + v_m^2 k^2}$ with $\omega_0^- = v_m/\Delta_0$, where $v_m$ is the limiting magnonic velocity. Expanding at small $k$ gives $\mathcal{A}^-/\omega_0^- = \Delta_0^2/(2a_0^2)$, so summing the two degenerate in-plane sublattice branches in Eq.~\eqref{eq:UniversalDW} recovers $\delta_{\mathrm{SW}} = \Delta_0$ identically. Thus, the universal spin-wave relation of Jose \textit{et al.}~\cite{lendinez2026universal} holds without modification for $90^\circ$ DWs in tetragonal antiferromagnets.

\section{Conclusions}
We have demonstrated that the static sine-Gordon equation with a transverse spin-orbit field admits an exact formulation in which every spin across the DW satisfies the Cardano cubic equation, with a position-dependent control parameter $\beta_{\mathrm{eff}}(x)$. Specifically, this unified solution, $2y_{\mathrm{loc}}^3 - y_{\mathrm{loc}} + \beta_{\mathrm{eff}}(x) = 0$ with $\beta_{\mathrm{eff}}(x) = \beta - \Delta_0^2 \partial_{xx}\phi / \cos\phi$, reveals a universal saturation field at the DW center, $u_{\mathrm{eff}}(x_0) = u_{\mathrm{sat}} = \sqrt{27/2} \approx 3.674$, which is independent of the applied field and matches the intrinsic tetragonal anisotropy field $H_K = 2K_{4\parallel}/\mu_s$. Furthermore, the theory provides parameter-free expressions for the effective DW width via both the exact exchange integral, $\Delta_{\mathrm{eff}}(h_y)/\Delta_0 = 4Q^2 / I(y)$, and the closed-form core-slope relation $\Delta(Q)/\Delta_0$. Finally, we have linked the DW width directly to the underlying SW spectrum of the multisublattice magnet~\cite{lendinez2026universal}, showing that the $90^\circ$ wall width $\Delta_0 = \delta_{\mathrm{SW}}$ is governed by the in-plane magnonic stiffness and anisotropy gap. The analytical predictions have been confirmed by atomistic spin dynamics simulations with quantitative agreement across the entire stability range up to the saddle-node bifurcation.
\begin{acknowledgments}
This work was supported by UPV/EHU (PES220619NIA4) and CSIC (PIE-20226AT018). We acknowledge funding from MCIN/AEI/10.13039/501100011033 and ERDF/ESF (``A way of making Europe''/``Investing in your future'') through grants CNS2023-144681 (M.Y.), PID2024-157112OB-C52 (U.A.), and Severo Ochoa CEX2024-001445-S (U.A.). T.~G. acknowledges financial support from PhD grants from Comunidad de Madrid Grant number No.~PIPF-2022/TEC-25377. R.M.O. acknowledges COST Action CA23136 CHIROMAG. This work is supported by JSPS KAKENHI (No.~20H00337 and No.~25H00611), JST CREST (No.~JP-MJCR20T1), and Waseda University Grant for Special Research Project (Grants No.~2024C-153, No.~2025C-133, and No.~2026C-482).
\end{acknowledgments}

\bibliography{bib}

\clearpage
\appendix
\section{Microscopic Derivation of the Sine-Gordon Equation} \label{app:microscopic_derivation}
This appendix details the derivation of the static Sine-Gordon equation (SGE) starting from the microscopic atomistic model of $\text{Mn}_2\text{Au}$.

\subsection{Microscopic Model and LLG Dynamics}
To describe the $\text{Mn}_2\text{Au}$ antiferromagnet, we write the microscopic magnetic energy $w = w_{\mathrm{ex}} + w_{\mathrm{ani}}$ as:
\begin{align}
    w = &-\sum_{\langle i,j \rangle} J_{ij} \mathbf{m}_i \cdot \mathbf{m}_j - K_{2\perp} \sum_i (\mathbf{m}_i \cdot \hat{\mathbf{z}})^2 \nonumber \\
    &- \frac{K_{4\parallel}}{2} \sum_i \left[ (\mathbf{m}_i \cdot \hat{\mathbf{u}}_1)^4 + (\mathbf{m}_i \cdot \hat{\mathbf{u}}_2)^4 \right], \label{eq:hamiltonian}
\end{align}
where $\mathbf{m}_i$ is the normalized magnetic moment on site $i$, the exchange sum runs over ordered pairs $\langle i,j \rangle$ following Refs.~\cite{Otxoa2020, RamaEiroa2022}, $J_1, J_2 < 0$ and $J_3 > 0$ are the exchange constants, and $\hat{\mathbf{u}}_{1,2} = (\hat{\mathbf{x}} \pm \hat{\mathbf{y}})/\sqrt{2}$ define the tetragonal easy axes in the basal plane. Here $K_{2\perp}$ is the out-of-plane hard-axis anisotropy and $K_{4\parallel}$ is the in-plane tetragonal anisotropy. Representative values for these parameters are listed in Table~\ref{tab:parameters}~\cite{Shick2010, Barthem2013, Roy2016, Evans2014, Collings_2023, ross2026temperature}. The large ratio between exchange and anisotropy ($|J_1|/K_{4\parallel} \approx 3 \times 10^4$) validates the continuum approximation.

\begin{table}[b]
\caption{Magnetic parameters of $\text{Mn}_2\text{Au}$ used in the atomistic simulations~\cite{Shick2010,Barthem2013,Roy2016,Collings_2023,Evans2014,ross2026temperature}. Exchange constants $J_{1,2,3}$ follow the ordered-pair convention~\cite{Otxoa2020,RamaEiroa2022}.}
\label{tab:parameters}
\begin{ruledtabular}
\begin{tabular}{@{}llr@{}}
Quantity & Symbol & Value (SI) \\
\hline
Lattice constant & $a_0$ & $3.328 \times 10^{-10}$~m \\
Atomic moment & $\mu_s$ & $4\mu_B = 3.716 \times 10^{-23}$~J/T \\
Exchange (interlayer 1) & $J_1$ & $-5.467 \times 10^{-21}$~J \\
Exchange (interlayer 2) & $J_2$ & $-7.345 \times 10^{-21}$~J \\
Exchange (intralayer FM) & $J_3$ & $1.588 \times 10^{-21}$~J \\
Out-of-plane anisotropy & $K_{2\perp}$ & $-1.303 \times 10^{-22}$~J \\
Tetragonal anisotropy & $K_{4\parallel}$ & $1.855 \times 10^{-25}$~J \\
Gilbert damping & $\alpha$ & $1.0 \times 10^{-3}$ \\
\end{tabular}
\end{ruledtabular}
\end{table}

The dynamics of the local moments is governed by the Landau-Lifshitz-Gilbert (LLG) equation~\cite{LL1935, Gilbert2004}:
\begin{equation}
    (1 + \alpha^2) \frac{d\mathbf{m}_i}{dt} = -\gamma \mathbf{m}_i \times \mathbf{H}_{\mathrm{eff},i} - \alpha\gamma \mathbf{m}_i \times \left( \mathbf{m}_i \times \mathbf{H}_{\mathrm{eff},i} \right), \label{eq:LLG}
\end{equation}
where $\mathbf{H}_{\mathrm{eff},i} = -\mu_s^{-1} \partial w / \partial \mathbf{m}_i + \mathbf{B}_{\mathrm{SO},i}$, $\mathbf{B}_{\mathrm{SO},i}$ is the staggered non-conservative spin-orbit field, $\mu_s$ is the atomic magnetic moment, $\gamma$ is the gyromagnetic ratio, and $\alpha$ is the dimensionless Gilbert damping parameter.

\subsection{Continuum Limit and Lagrangian}
Passing to the continuum limit, we define the N\'{e}el vector $\mathbf{l} = (\mathbf{m}_A - \mathbf{m}_B)/2$ and net magnetization $\mathbf{m} = (\mathbf{m}_A + \mathbf{m}_B)/2$. In the exchange-dominated AFM regime, adiabatic elimination of the magnetization yields $\mathbf{m} \approx \frac{\hbar}{2A} \mathbf{l} \times \partial_t \mathbf{l}$~\cite{RamaEiroa2022}, where $A$ is the homogeneous exchange constant.

The system is described by the Lagrangian density $\mathcal{L}$ and the Rayleigh dissipation function $\mathcal{R} = \alpha \hbar (\partial_t \mathbf{l})^2$~\cite{Otxoa2020, RamaEiroa2022}:
\begin{equation}
\begin{split}
    \mathcal{L} ={}& \frac{2\hbar^2}{A} (\partial_t \mathbf{l})^2 - \frac{a_{\mathrm{ex}}}{8} (\partial_x \mathbf{l})^2 \\
    & + \frac{K_{4\parallel}}{2} \left[ (\mathbf{l} \cdot \hat{\mathbf{u}}_1)^4 + (\mathbf{l} \cdot \hat{\mathbf{u}}_2)^4 \right] + \mu_s \mathbf{l} \cdot \mathbf{B}_{\mathrm{SO}},
\end{split}
\label{eq:Lagrangian}
\end{equation}
with the effective exchange stiffness $a_{\mathrm{ex}} = 8 a_0^2 \left( J_3 + |J_1|/2 \right) = 3.831 \times 10^{-39}$~J$\cdot$m$^2$. The strong out-of-plane anisotropy $K_{2\perp}$ confines the N\'{e}el vector to the basal plane, $\mathbf{l} = (\cos\phi, \sin\phi, 0)$. In terms of $\phi$, the tetragonal anisotropy is $V_{\mathrm{ani}}(\phi) = -\frac{K_{4\parallel}}{8} (3 - \cos 4\phi)$, giving an energy barrier $\Delta V = K_{4\parallel}/4$. Coupling to the staggered spin-orbit field $\mathbf{B}_{\mathrm{SO}} = -H_{\mathrm{SO}}^y \hat{\mathbf{y}}$ yields the interaction density $-\mu_s H_{\mathrm{SO}}^y \sin\phi$.

\subsection{Sine-Gordon Equation}
Substituting the in-plane parameterization into the variational principle yields the reduced Lagrangian density:
\begin{equation}
\begin{split}
    \mathcal{L}[\phi] ={}& \frac{2\hbar^2}{A} (\partial_t\phi)^2 - \frac{a_{\mathrm{ex}}}{8} (\partial_x\phi)^2 \\
    & + \frac{K_{4\parallel}}{8} (3 - \cos 4\phi) - \mu_s H_{\mathrm{SO}}^y \sin\phi. 
\end{split}
\end{equation}
Applying the Euler-Lagrange equations with Rayleigh dissipation yields:
\begin{equation}
\begin{split}
    &\frac{16\hbar^2}{a_{\mathrm{ex}} A} \partial_{tt}\phi - \partial_{xx}\phi - \frac{2K_{4\parallel}}{a_{\mathrm{ex}}} \sin 4\phi \\
    &\qquad - \frac{4\mu_s H_{\mathrm{SO}}^y}{a_{\mathrm{ex}}} \cos\phi = -\frac{8\alpha\hbar}{a_{\mathrm{ex}}} \partial_t\phi. 
\end{split}
\label{eq:EL_assembled}
\end{equation}
This equation identifies the characteristic physical scales of the system: the magnonic velocity $v_m = \sqrt{a_{\mathrm{ex}} A}/(4\hbar)$, the zero-field equilibrium width $\Delta_0 = \sqrt{a_{\mathrm{ex}}/(8K_{4\parallel})}$, the reduced transverse field $h_y = 4\mu_s H_{\mathrm{SO}}^y / a_{\mathrm{ex}}$, and the damping rate $\eta = 8\alpha\hbar / a_{\mathrm{ex}}$.

Rewriting Eq.~\eqref{eq:EL_assembled} with these scales gives the sine-Gordon equation:
\begin{equation}
    \frac{1}{v_m^2} \partial_{tt}\phi - \partial_{xx}\phi - \frac{\sin(4\phi)}{4\Delta_0^2} - h_y \cos\phi = -\eta \partial_t\phi.
\end{equation}
In the static regime ($\partial_t \to 0, \partial_{tt} \to 0$), multiplying by $-1$ recovers Eq.~\eqref{eq:static_SGE}:
\begin{equation}
    \partial^2_x\phi + \frac{\sin(4\phi)}{4\Delta_0^2} + h_y \cos\phi = 0.
\end{equation}

\section{\texorpdfstring{Standard Solution of the Cardano Equation}{Standard Solution of the Cardano Equation}}\label{app:cardano}
This appendix summarizes the algebraic solution of the cubic Cardano equation and the determination of the saddle-node bifurcation point.

\subsection{Cardano Solution}
In domain regions where the profile is uniform ($\partial_{xx}\phi = 0$), setting $y = y_{\mathrm{loc}}$ reduces Eq.~\eqref{eq:central_cubic} to the depressed cubic
\begin{equation}
    y^3 + py + q = 0, \quad p = -\frac{1}{2}, \quad q = \frac{\beta}{2}. \label{eq:depressed_cubic}
\end{equation}
Writing $y = a + b$ yields
\begin{equation}
    (a^3 + b^3 + q) + (3ab + p)(a + b) = 0.
\end{equation}
Requiring $a^3 + b^3 = -q$ and $ab = -p/3$ gives
\begin{equation}
    a = \left(-\frac{q}{2} \pm \sqrt{D}\right)^{1/3}, \quad b = \left(-\frac{q}{2} \mp \sqrt{D}\right)^{1/3},
\end{equation}
where the discriminant is
\begin{equation}
    D = \frac{q^2}{4} + \frac{p^3}{27} = \frac{\beta^2}{16} - \frac{1}{216} = \frac{1}{16}\left( \beta^2 - \frac{2}{27} \right).
\end{equation}
Defining $\omega = e^{i 2\pi/3}$, the three roots are $y = a + b$, $y = a\omega + b\omega^2$, and $y = a\omega^2 + b\omega$.

\subsubsection{\texorpdfstring{Subcritical regime: $D < 0$, $|\beta| < \sqrt{2/27}$, $|u| < 1$}{Subcritical regime}}
In this regime $D < 0$, yielding three real roots. Setting $y = r\cos\theta$ and comparing with $\cos(3\theta) = 4\cos^3\theta - 3\cos\theta$ gives
\begin{equation}
    r = \sqrt{\frac{2}{3}}, \quad \theta = \frac{1}{3}\arccos\left( -\sqrt{\frac{27}{2}}\beta \right) + \frac{2n\pi}{3},
\end{equation}
with $n \in \{0, 1, 2\}$. Using $u = -\sqrt{27/2}\beta$, the physical branch corresponding to the domain boundary is
\begin{equation}
    y(u) = \sqrt{\frac{2}{3}}\cos\left( \frac{\arccos u}{3} \right).
\end{equation}

\subsubsection{\texorpdfstring{Supercritical regime: $D > 0$, $|\beta| > \sqrt{2/27}$, $|u| > 1$}{Supercritical regime}}
When $D > 0$, there is one real root. Using $y = r\cosh\theta$ and the hyperbolic identity $\cosh(3\theta) = 4\cosh^3\theta - 3\cosh\theta$, the real root for $\beta < -\sqrt{2/27}$ ($u > 1$) is
\begin{equation}
    y(u) = \sqrt{\frac{2}{3}}\cosh\left( \frac{\operatorname{arccosh} u}{3} \right).
\end{equation}

\vspace{2ex}
\subsection{\texorpdfstring{Range of $\beta_{\mathrm{eff}}$}{Range of beta eff}}
From the static sine-Gordon equation,
\begin{equation}
    \beta_{\mathrm{eff}}(x) = \beta - \Delta_0^2 \frac{\partial^2_x\phi}{\cos\phi} = \sin\phi(1 - 2\sin^2\phi).
\end{equation}
For $\phi \in [\pi/4, 3\pi/4]$ across the $90^\circ$ wall, $\sin\phi \in [1/\sqrt{2}, 1]$, which establishes the bound
\begin{equation}
    -1 \le \beta_{\mathrm{eff}}(x) \le 0 \iff 0 \le u_{\mathrm{eff}}(x) \le \sqrt{\frac{27}{2}} \approx 3.674.
\end{equation}

\subsection{Bifurcation Point}
In the exchange integral, Eq.~\eqref{eq:exchange_integral}, the radical $\sqrt{z} \equiv \sqrt{w^2 + 2yw + 3y^2 - 1}$ must remain real throughout the integration interval $w \in [y, 1]$. Because $\partial_w z = 2(w + y) > 0$ for $w \ge y > 0$, the function $z(w)$ increases monotonically, reaching its minimum at the lower boundary $w = y$:
\begin{equation}
    z_{\min} = z(w = y) = 6y^2 - 1.
\end{equation}
Requiring $z_{\min} \ge 0$ sets the condition $y \ge 1/\sqrt{6}$. At the critical reduced field $u = -1$, the subcritical root evaluates to
\begin{equation}
    y(-1) = \sqrt{\frac{2}{3}}\cos\left( \frac{\pi}{3} \right) = \frac{1}{\sqrt{6}}.
\end{equation}
Thus, $u = -1$ marks the saddle-node bifurcation below which no real static DW solution exists.

\end{document}